\documentclass[twocolumn,trackchanges]{aastex701}

\newcommand{\bs}{\boldsymbol}

\definecolor{ao(english)}{rgb}{0.0, 0.5, 0.0}

\usepackage{graphicx}
\graphicspath{{./}{Figures/}}

\usepackage{subcaption}
\usepackage[export]{adjustbox}
\usepackage{amsmath}

\usepackage{tikz}
\usetikzlibrary{arrows.meta,calc,positioning,angles,quotes}
\usepackage{float}

\begin{document}

\title{Probing Kink-Driven Nonthermal Emission in Jets Using 3D PIC Simulations}

\author[orcid=0000-0002-9633-0359,sname=Rahbardar]{Mehrnoosh Rahbardar}
\affiliation{Physics Department and McDonnell Center for the Space Sciences, Washington University in St.\ Louis; MO, 63130, USA}
\email[show]{m.rahbardarmojaver@wustl.edu}  

\author[orcid=0000-0002-4738-1168, sname=Chen]{Alexander Chen} 
\affiliation{Physics Department and McDonnell Center for the Space Sciences, Washington University in St.\ Louis; MO, 63130, USA}
\email{alex.chen@giantflares.com}

\author[orcid=0000-0002-0108-4774, sname=Yuan]{Yajie Yuan}
\affiliation{Physics Department and McDonnell Center for the Space Sciences, Washington University in St.\ Louis; MO, 63130, USA}
\email{yajiey@wustl.edu}

\begin{abstract}
Relativistic jets are thought to be magnetically dominated at launch, raising the question of how magnetic energy is transferred to the particles that produce their nonthermal emission. One candidate is the kink instability, a helical distortion of the jet that can drive magnetic dissipation. We use three-dimensional particle-in-cell simulations of a jet column with and without synchrotron cooling to study how radiative losses affect the instability and the polarization of the emitted light. Strong cooling leaves the global kink dynamics and magnetic energy dissipation nearly unchanged. It confines the X-ray emission to the vicinity of current sheets, while optical emission arises from a larger volume. Kink-driven dissipation can thus produce energy stratification without a shock. Near the flare peak, the X-ray polarization degree exceeds the optical polarization degree, as observed in several high-synchrotron-peaked blazars.

\end{abstract}


\section{Introduction}
Relativistic jets are among the most powerful particle accelerators in the universe, producing broadband nonthermal radiation that extends from radio wavelengths to $\gamma$ rays. They are launched by accreting compact objects in active galactic nuclei (AGN), gamma-ray bursts (GRBs), and tidal disruption events, and are thought to be Poynting-flux dominated near their base and to remain strongly magnetized far from their launching regions \citep{BlandfordZnajek1977, BlandfordPayne1982, Spruit2010}. Their emission therefore requires that a substantial fraction of the magnetic energy be converted into nonthermal particles, but where and how this conversion occurs remains an open problem.

Relativistic shocks are inefficient particle accelerators in magnetized flows: pair shocks with the perpendicular field geometry expected in jets accelerate particles efficiently only if the magnetization $\sigma\lesssim10^{-3}$ \citep{2009ApJ...698.1523S, 2013ApJ...771...54S}, which motivates dissipation through magnetic reconnection and current-driven instabilities. Among the latter, the kink ($m=1$) instability is a natural candidate: as a jet expands, the toroidal field ($B_\phi\propto R^{-1}$) decays more slowly than the poloidal field ($B_p\propto R^{-2}$), so the field becomes increasingly toroidal and prone to kinking \citep{Begelman1998, Lyubarskii1999, 2006A&A...450..887G}. Linear analyses have established the growth rates and unstable wavelengths of the kink mode both in pressure-supported columns \citep{Begelman1998} and in force-free columns, in the nonrelativistic \citep{2000A&A...355..818A} and relativistic \citep{Lyubarskii1999, 2009ApJ...697.1681N, 2013MNRAS.434.3030B} regimes, and three-dimensional relativistic MHD simulations have followed it into the nonlinear regime. These simulations show the jet column distorting into a helix, forming current sheets and turbulence, and dissipating a sizable fraction of its magnetic energy within a few Alfv\'en crossing times \citep{2009ApJ...700..684M, 2019ApJ...884...39B, 2021MNRAS.501.2836B}. MHD, however, cannot determine how the dissipated energy is divided between heating and nonthermal acceleration, or the shape of the resulting particle spectrum, and both are needed to predict the emission.

Particle-in-cell (PIC) simulations address this from first principles. \citet{Alves2018} performed the first three-dimensional PIC simulations of a kink-unstable relativistic jet that started out with gas pressure balancing the hoop stress of the toroidal magnetic field. They showed that the kink instability efficiently produces nonthermal power-law particle distributions; particles are energized mainly by the electric field induced by the large-scale kink motions of the jet column, gaining energy through curvature drift along it. \citet{Davelaar2020} examined force-free equilibria with different magnetic pitch profiles and found that particles are first accelerated in current sheets formed during the nonlinear stage and then heated by the turbulence that follows. \citet{Ortunio2022} extended these studies to a broader family of equilibria in which the tension of the toroidal field is balanced partly by an axial magnetic field and partly by gas pressure, spanning the range from pressure-supported to force-free columns. They found efficient particle acceleration whenever gas pressure contributes to the force balance, whereas in their force-free case the acceleration was inefficient, which they attributed to the low magnetization of that configuration. These studies share two limitations that matter for observations. First, they neglect radiative losses. For the one-zone fits to Mrk~421 and Mrk~501 discussed in Section~\ref{sec:num}, the estimated synchrotron cooling time of electrons emitting at 1~keV is comparable to the light-crossing time of the emitting region. Such cooling can confine the highest-energy particles near their acceleration sites and shape both the high-energy spectrum and the spatial distribution of the emission. Second, they characterize the particle energy distribution but do not predict observables such as light curves and polarization.

Such predictions can now be tested directly. Observations by the Imaging X-ray Polarimetry Explorer (IXPE) have revealed significant and variable polarization degrees in blazars, often exceeding those observed in the optical band \citep{Liodakis2022, Kouch2024}. These measurements place strong constraints on the geometry of the emitting region, the magnetic-field structure, and the underlying particle acceleration process. Interpreting these observations requires theoretical models that self-consistently connect plasma kinetics, radiation, and polarization.

In this work, we address both limitations using three-dimensional PIC simulations of kink-driven particle acceleration that include strong synchrotron cooling, and we predict the resulting observables. We simulate the evolution of a force-free, non-rotating jet in its comoving frame and follow the nonlinear development of the kink instability. By transforming particle trajectories and electromagnetic fields to the observer frame, we compute synchrotron spectra, light curves, and polarization properties directly from the simulation data. Our primary goals are to (i) assess how strong radiative cooling modifies particle acceleration and magnetic dissipation in kink-unstable jets, (ii) characterize the resulting synchrotron emission across optical and X-ray bands, and (iii) examine whether kink-driven dissipation can reproduce key polarization trends observed by IXPE.
\section{Simulation setup} \label{sec:num}
We start with a cylindrical, non-rotating, force-free equilibrium of a pair plasma as a simplified representation of a section of the jet in its comoving frame before any kink instability develops. The motivation for the force-free configuration is that jets are believed to be launched electromagnetically and is dominated by Poynting flux initially. Although there are different families of force-free equilibria in a cylindrical geometry, as an example, we use one of the configurations studied by \citet{2019ApJ...884...39B} and \citet{Davelaar2020}. In particular, the magnetic field components are given by (we use primes to denote quantities in the comoving frame)
\begin{align}
    B_z' &= \frac{B_0'}{(1 + (r/r_c)^2)^{\zeta}},\\
    B_\phi' &= B_z'\frac{r_c}{r}\,\sqrt{\frac{[1+(r/r_c)^2]^{2\zeta} - 1 - 2\zeta\,(r/r_c)^2}{2\zeta -1}},
\end{align}
in a coordinate system where $r$ is the cylindrical radius, $\phi$ is the azimuth angle, and $z$ is along the jet axis. Here $r_c$ is the jet core radius, and $B_0$ is the strength of the magnetic field at the center of the jet.
The parameter $\zeta$ determines how the magnetic pitch $P \equiv rB_z'/B_\phi'$ changes with $r$. We consider $\zeta > 1$, specifically, $\zeta = 1.44$, which indicates decreasing pitch with increasing $r$ \citep[DP in][]{Davelaar2020}. 
We choose this decreasing-pitch configuration because the particle spectra of \citet{Davelaar2020} suggest that, of the pitch profiles they studied, it accelerates particles most efficiently. In the initial equilibrium, the plasma number density and pressure are uniform. The plasma is charge neutral, but electrons and positrons drift in opposite directions to provide the current $\mathbf{j}'=(c/4\pi)\nabla'\times\mathbf{B}'$. The force-free equilibrium guarantees that the total force density on the plasma $\mathbf{f}'=\mathbf{j}'\times\mathbf{B}'/c=\mathbf{0}$. As has been shown by \citet{2019ApJ...884...39B} and \citet{Davelaar2020}, the configuration is unstable to kink instability. The maximum growth rate of $\Lambda_{\rm max}=0.133v_A/P_0$ occurs at a wave number $k_{\rm max}\simeq 0.745/P_0$, where $P_0$ is the magnetic pitch on the axis and $v_A$ is the Alfv\'{e}n speed~\citep{2000A&A...355..818A,2019ApJ...884...39B}. In our configuration, $P_0=r_c\sqrt{1/\zeta}=0.833$ and the fastest growing mode has a wavelength $\lambda_{\rm max}=2\pi/k_{\rm max}\simeq 7r_c$.

We use the force-free equilibrium as our initial condition and carry out fully three dimensional kinetic simulations of the kink instability using our GPU-accelerated PIC code \emph{Aperture}.
The simulations are performed on a three dimensional Cartesian computational domain with lengths on each side $L_x'=L_y'=L_z'=21\,r_c$, chosen so that $L_z'$ accommodates three wavelengths of the fastest growing mode.
We choose the plasma density $n'$ such that the plasma skin depth $\lambda_p'=c/\omega_p'=\sqrt{m_ec^2/(4\pi n'e^2)}\approx0.05 r_c$. The strength of the magnetic field is chosen such that the nominal cyclotron frequency of electrons/positrons is $\omega_B'=eB_0'/(m_ec)=200 c/r_c$. The nominal magnetization is then $\sigma_0=B_0'^2/(4\pi n' m_e c^2)=\omega_B'^2/\omega_p'^2=$$\,111$. With this choice of $B_0'$ and $n'$, the initial drift speed of electrons/positrons as required by the current is $v'\lesssim0.67c$. The pair plasma is cold initially, with a temperature $kT/(m_ec^2)=10^{-2}$. Our grid has 1536 cells per dimension with 10 particles per cell; since the cell size $\Delta x'=0.0137r_c$, the plasma skin depth is resolved with $\lambda_p'/\Delta x'\simeq 3.85$ cells. 
We apply periodic boundary conditions in the $z'$ direction, whereas in the $x'$ and $y'$ directions we fix the field to the initial values and escaping particles are absorbed.

\begin{figure*}[t]
    \centering
    \includegraphics[width = \textwidth]{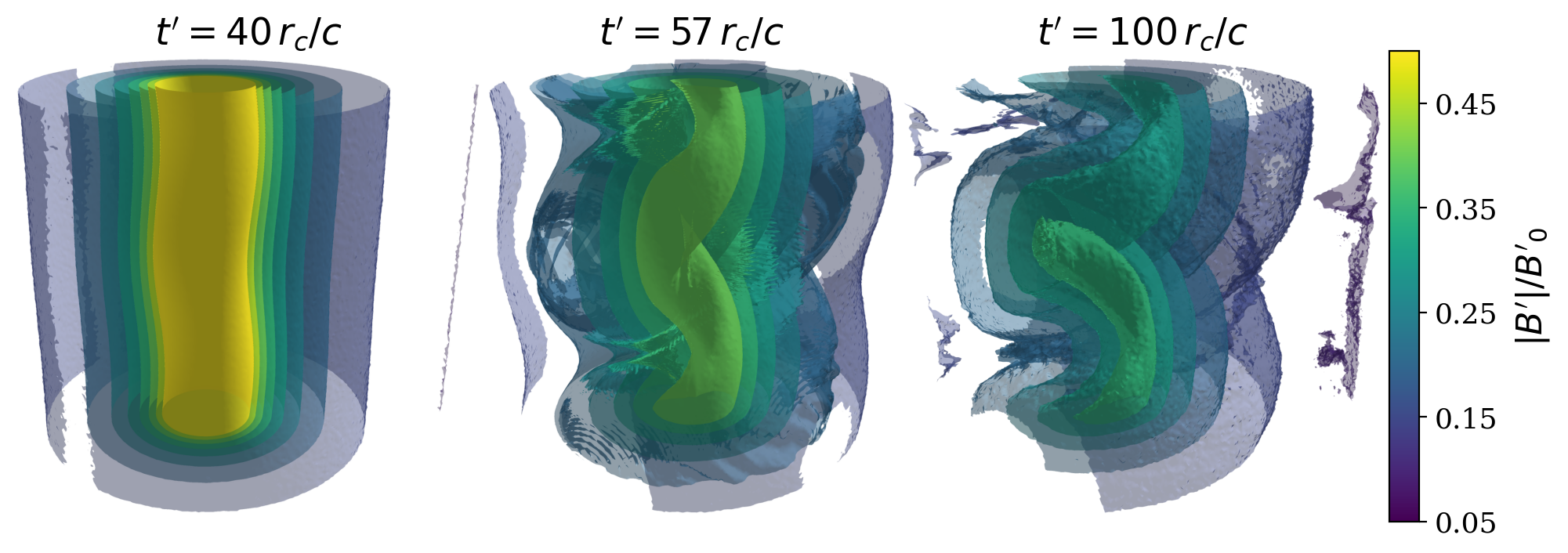}
    \caption{Three-dimensional contours of the magnetic field strength showing the evolution of the jet and the development of the kink instability.
    Left ($t'=40\,r_c/c$): the linear growth stage, where the core is only slightly distorted. Middle ($t'=57\,r_c/c$): the fully developed nonlinear stage, where the deformation of the core is pronounced. Right ($t'=100\,r_c/c$): the onset of the turbulent phase. For clarity the rendering shows a centred sub-volume, $|x'|,|y'|,|z'|\le5\,r_c$ (about half the domain in each direction), so roughly $1.4$ of the three wavelengths present along $z'$ are visible. }
    \label{fig:3D}
\end{figure*}

We perform two simulations starting from the same initial condition, one without synchrotron cooling, and the other with synchrotron cooling. To include synchrotron cooling, we add to the particle equation of motion the synchrotron radiation reaction force \citep{1975ctf..book.....L}\footnote{In the radiation reaction force, we have neglected the term that depends on the total time derivative of the electromagnetic field along the particle trajectory, as this term is negligible compared to the other two terms~\citep[e.g.][]{2016MNRAS.457.2401C}.}
\begin{align}{\label{F_rad_th}}
    \boldsymbol{F}_{\rm rad}
    &=
    \frac{2}{3}r_e^2\left[(\boldsymbol{E}+\boldsymbol{\beta}\times\boldsymbol{B})\times\boldsymbol{B}+(\boldsymbol{E}\cdot\boldsymbol{\beta})\boldsymbol{E}\right]\nonumber\\
    &-\frac{2}{3}r_e^2\gamma^2
    \big[(
        \boldsymbol{E} + \bs{\beta} \times \boldsymbol{B})^2
        -(\boldsymbol{\beta}\cdot\boldsymbol{E})^ 2 \big]\bs{\beta},
\end{align}
where $r_e = e^2/m_e c^2$ is the electron radius, $\boldsymbol{\beta}$ is the particle's velocity divided by the speed of light $c$ and $\gamma = 1/\sqrt{1-\beta^2}$ is the particle's Lorentz factor.
Then the characteristic synchrotron cooling time scale $\tau_{\rm cool}'$ in the simulation frame (jet comoving frame) is
\begin{align}\label{tau_th}
    \tau_{\rm cool}' = \cfrac{3 m_e c}{2 r_e^2 B'^2 \gamma'}.
\end{align}
for a particle of Lorentz factor $\gamma'$ moving perpendicular to the \emph{local} field $B'$.
In our simulations, with a given $B'$ and $\gamma'$, one can still vary the cooling time scale $\tau_{\rm cool}'$ by rescaling the dimensionless ratio $r_e/r_c$. For our cooling run, we set $r_e/r_c=1.5\times 10^{-4}$,
which corresponds to a characteristic synchrotron cooling timescale of $\tau_{\rm cool}'=0.1\,r_c/c$ for a particle with $\gamma'=10$ in a magnetic field of strength $B'=100\,m_ec^2/er_c$. Note that this is the typical \emph{local} field strength, about half the initial on-axis value $B_0'=200\,m_ec^2/(er_c)$. In subsequent sections, we will show that in our simulations the highest energy particles reach $\gamma'\gtrsim 10$, and they are considered to be emitting in the X-ray range.
Combining Equation~\ref{tau_th} with the critical synchrotron frequency $\nu_c=3eB\gamma^2/(4\pi m_ec)$, electrons radiating at a comoving photon energy $\varepsilon'=\varepsilon_{\rm obs}(1+z)/\delta$ cool on a timescale
\begin{align}\label{tau_obs}
  \tau_{\rm cool}' \simeq &1.2\times10^{6}\,{\rm s}\,
  \left(\frac{\varepsilon_{\rm obs}}{1\,{\rm keV}}\right)^{-1/2} \nonumber\\ 
    \times & \left(\frac{\delta}{20}\right)^{1/2}
  \left(\frac{B'}{40\,{\rm mG}}\right)^{-3/2},
\end{align}
where $\delta$ is the Doppler factor, $B'$ the comoving field strength and $\varepsilon_{\rm obs}$ the photon energy in the observer frame with zero red shift ($z=0$). The normalisation of the expression is chosen to match the one-zone synchrotron self-Compton modelling of the high-synchrotron-peaked BL~Lac objects Mrk~421 ($B'=38\,$mG, $R=5\times10^{16}\,$cm, $\delta=20$) and Mrk~501 ($B'=15\,$mG, $R=1.3\times10^{17}\,$cm, $\delta=12$) derived from simultaneous multiwavelength campaigns \citep{2011ApJ...727..129A, 2011ApJ...736..131A, 2015A&A...576A.126A},  and is consistent with the broader ranges $B'\sim0.1$--$2\,$G and $R\sim(4\text{--}25)\times10^{15}\,$cm obtained from SED modelling of large blazar samples \citep{2008MNRAS.385..283C}. Identifying the emission-region size with the jet core radius, $r_c\sim R$, these parameters give $\tau_{\rm cool}'\approx0.8\,r_c/c$ for Mrk~421 and $\approx0.9\,r_c/c$ for Mrk~501 at $\varepsilon_{\rm obs}=1\,$keV. Our adopted value of $\tau_{\rm cool}'=0.1\,r_c/c$ for particles with $\gamma'=10$ in the representative local field therefore explores a strong-cooling case relative to these two one-zone estimates.

We disable cooling for mildly relativistic particles by imposing a threshold \(\gamma' \le 1.1\); particles with \(\gamma'>1.1\) are subject to radiative cooling.

\section{Global evolution}
\begin{figure*}[t]
    \centering
    \includegraphics[width = \textwidth]{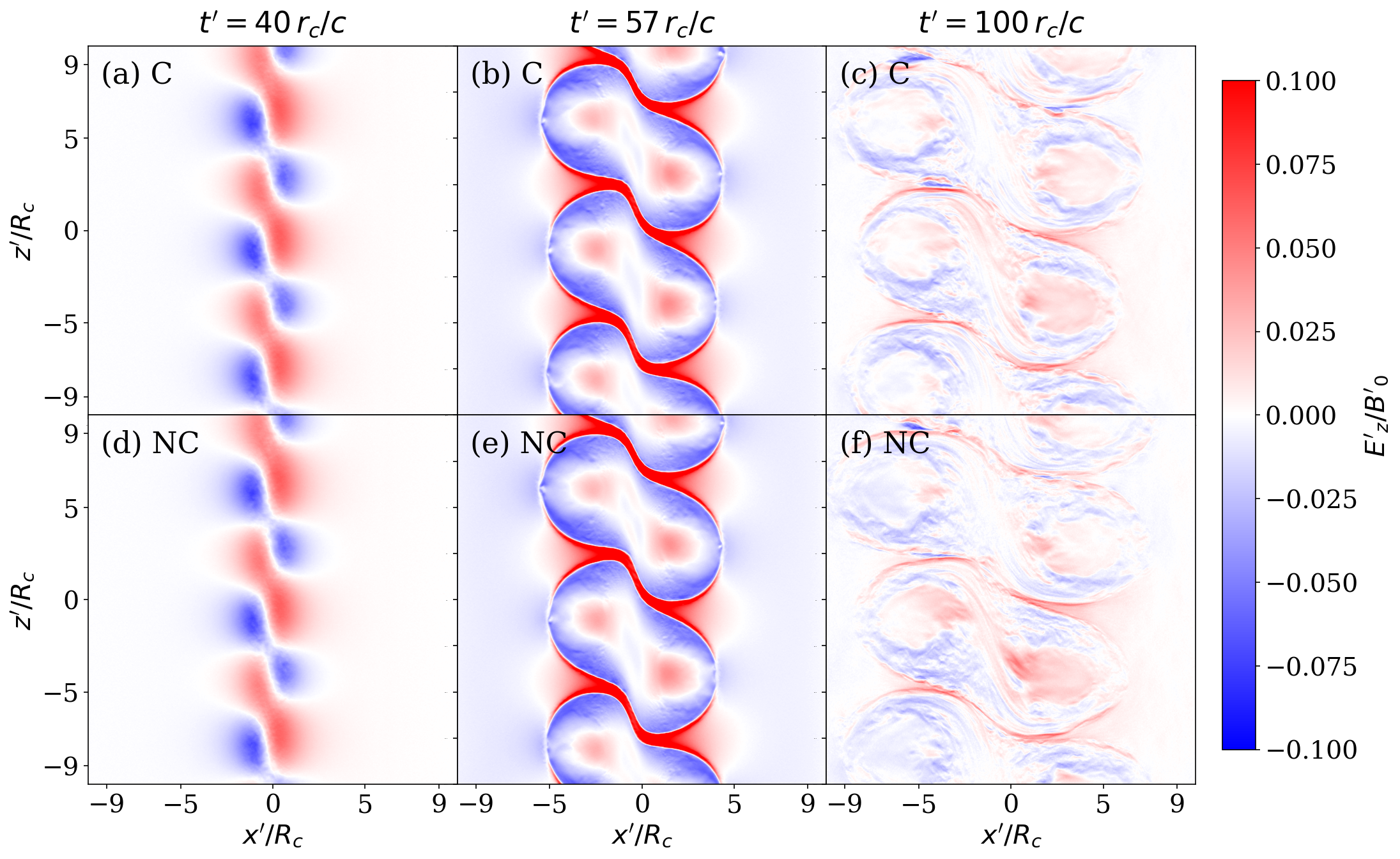}
    \caption{Evolution of $E'_z$ on the $y'=0$ slice for both runs; the colour bar spans $-0.1$ to $0.1$ represeinting $E'_z/B_0'$. 
    Top row (panels a--c, labelled C): the cooling run at $t'=40$, $57$ and $100\,r_c/c$. Bottom row (panels d--f, labelled NC): the same quantity and times for the run without cooling. The three wavelengths of the fastest growing mode are clearly visible along $z'$, and the two runs remain closely similar through the nonlinear stage, diverging only slightly when the domain becomes turbulent.}
    \label{fig:Ez}
\end{figure*}

In both the non-cooling run and cooling run, we observe similar global dynamics. Since we did not add any perturbation to the initial equilibrium, the kink instability develops from the thermal noise\footnote{Initially, the counterstreaming of electrons and positrons at the center of the jet triggers two stream instability, leading to a small electric field along the jet and slight particle energization. However, this does not affect the kink instability that develops later.}. During the linear growth stage, the jet core starts to show a helical deformation, as evident in the left panel of Figure \ref{fig:3D}, where we plot the three dimensional contours of the magnetic field strength. At the same time, a corresponding electric field is generated due to the displacement of the plasma. This can be clearly seen in the left panels of Figure \ref{fig:Ez}, which shows the $z'$ component of the electric field on the $y'=0$ plane. Since our box size in the $z'$ direction $L_z'\simeq 3\lambda_{\rm max}$, the fastest growing mode has 3 wavelengths along $z$ in our simulation domain. 

We measure the linear growth rate of the kink mode following \citet{2019ApJ...884...39B}, from the exponential rise of the box-averaged electric energy $\langle E^2\rangle\propto e^{2\Lambda t'}$, where $\Lambda$ is the growth rate. 
We obtain $\Lambda=0.19\,c/r_c$ for both of the runs with and without cooling throughout $34<t'[\,r_c/c]<45$, confirming that radiative losses do not affect the linear stage of the instability. This is in good agreement with the linear prediction $\Lambda_{\rm max}=0.133\,v_A/P_0=0.16\,c/r_c$, where $v_A/c=\sqrt{\sigma_0/(1+\sigma_0)}=0.996$ for $\sigma_0=111$, and with the growth rates $\Lambda \simeq 0.16$ obtained for the same decreasing-pitch configuration by \citet{2019ApJ...884...39B}. 

As the kink instability enters the nonlinear stage, we see the helical structure of the jet continue to deform and bulge out (middle panels of Figure \ref{fig:3D} and Figure \ref{fig:Ez}). Eventually, the jet structure is destroyed; the plasma and fields become turbulent in the simulation box (right panels of Figure \ref{fig:3D} and Figure \ref{fig:Ez}). The overall picture is consistent with \citet{2019ApJ...884...39B} and \citet{Davelaar2020}.

\begin{figure} [t]
    \centering
    \includegraphics[height=2.5 in]{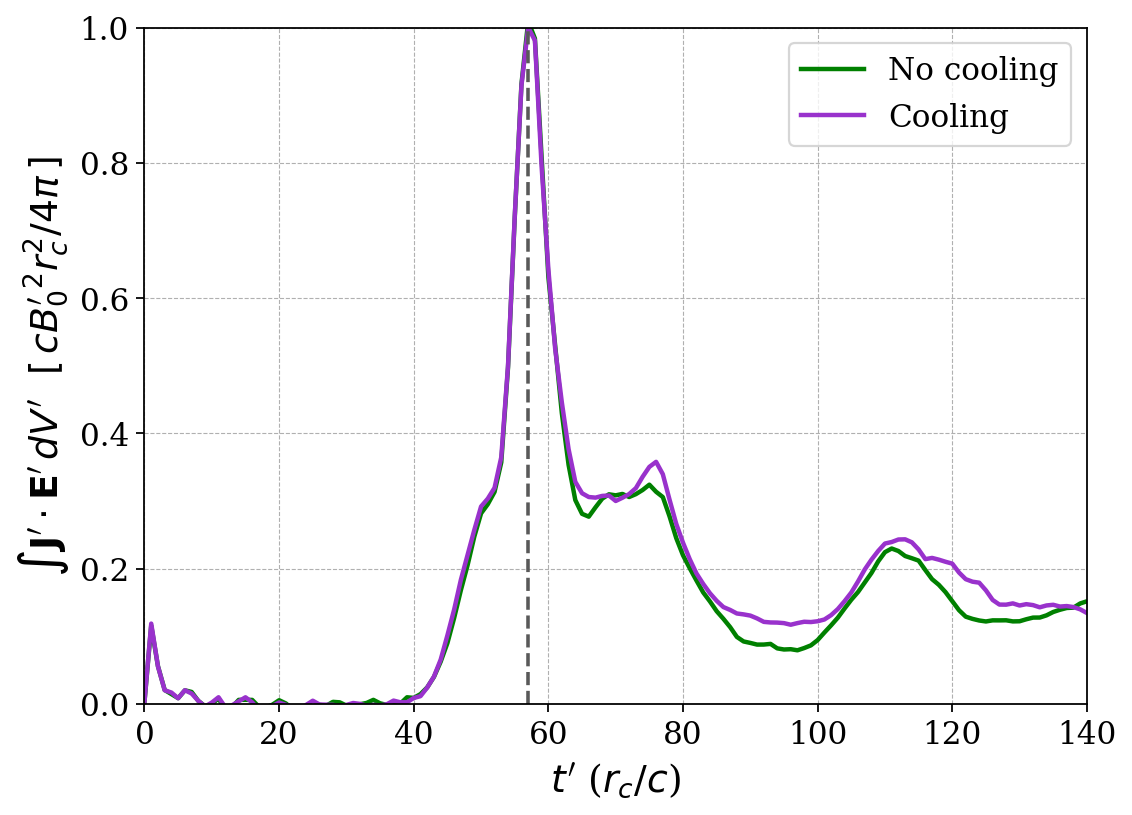}
    \caption{Volume-integrated dissipation rate $\int\mathbf{J'}\cdot\mathbf{E'}\,dV'$ over time, in units of $cB_0'^2r_c^2/4\pi$: the purple line is the cooling run and the green line the run without cooling. Both curves peak at $t'=57\,r_c/c$ (vertical line), reaching $\simeq1.0$, and are nearly indistinguishable throughout, confirming that synchrotron cooling has little effect on the global magnetic dissipation. A broad secondary maximum spans $t'\simeq67$–$78\,r_c/c$ (peaking at $75$) and a third at $t'\simeq111\,r_c/c$ during the turbulent phase. The small early feature at $t'\lesssim5\,r_c/c$ is the transient from the initial condition to the physical equilibrium.}
    \label{Dissipation_rate}
\end{figure}
The development of kink instability leads to the dissipation of magnetic energy. Figure ~\ref{Dissipation_rate} shows the dissipation rate as a function of time for both the non-cooling and cooling runs.
The dissipation rate in both runs peaks at $t' = 57\,r_c/c$ ; by this time, the kink mode has fully developed and entered the nonlinear growth phase (Figure~\ref{fig:3D}). By the end of the simulation, about $35.5\%$ and $34.3\%$ of the magnetic energy has been dissipated in the non-cooling run and the cooling run, respectively.

\begin{figure*}[h!]
    \centering
    \includegraphics[width=\textwidth]{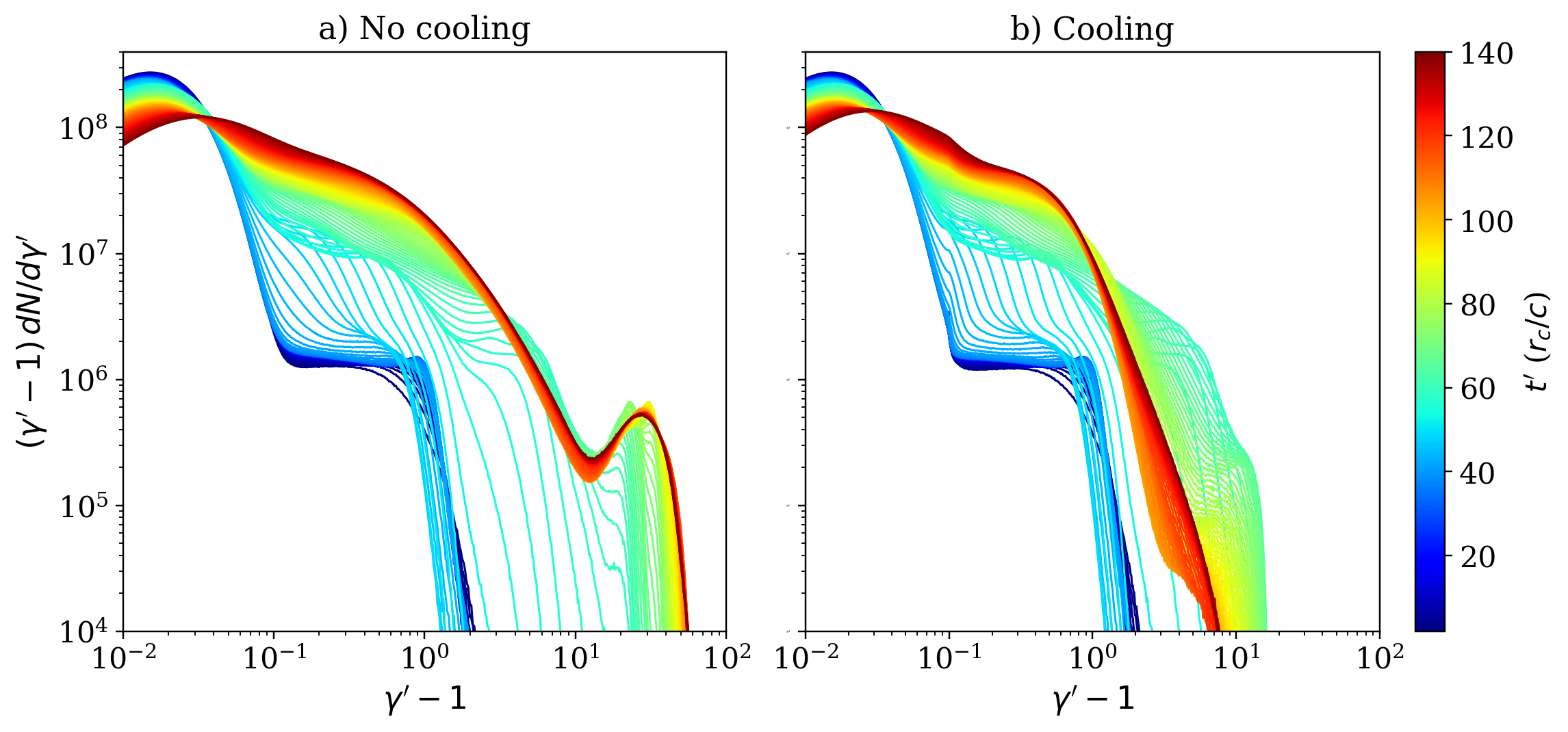}
    \caption{Particle energy spectrum $(\gamma'-1)\,dN/d\gamma'$ over time; the colour bar runs from dark blue at the initial condition to dark red after the plasma has reached the turbulent phase at the end of the simulation. (a) Without cooling, particles continue to gain energy until the end of the run: the nonthermal tail extends to $\gamma'-1\sim50$ and a bump develops near $\gamma'-1\sim25$. (b) With cooling, the highest particle energies ($\gamma'-1\sim15$) occur around the time of maximum magnetic energy dissipation and the tail then recedes to $\gamma'-1\sim5$; no high-energy bump forms. In both runs a nonthermal tail is present at every time after the kink instability is fully developed, and the thermal component evolves almost identically.}
    \label{fig:Energy_spectrum}
\end{figure*}

We observe nonthermal particle acceleration during the evolution of the kink instability.
Figure~\ref{fig:Energy_spectrum} shows the energy spectrum of particles over time for both runs. 
In the non-cooling run (Figure \ref{fig:Energy_spectrum}a), we see rapid particle energization between $t'\sim 40r_c/c$ and $t'\sim 60 r_c/c$, when the kink instability evolves from the linear stage to the nonlinear stage. The particle distribution quickly develops a nonthermal tail that extends to $\gamma'\sim 20$. After $t'\sim 60 r_c/c$, the plasma and fields become turbulent; we see a more gradual heating of the thermal component of the distribution, and the buildup of a bump at the high energy tail of the spectrum. Eventually, by $t'\sim100\,r_c/c$, $\gamma_{\rm max}'$ converges to $\sim 50$.

In the cooling run (Figure \ref{fig:Energy_spectrum}b), we still see the initial rapid energization. Particles reach the highest energies with $\gamma_{\rm max}'\sim16$ around $t'\sim 60r_c/c$, when the magnetic field energy dissipation rate is maximal. However, these high energy particles cool down quickly; the slow acceleration during the turbulent phase cannot compensate for the cooling loss, and the high energy tail diminishes with time after $t'\sim 60r_c/c$, receding to $\gamma_{\rm max}'\sim6$ by the end of the run. The thermal population of particles still experience heating as their cooling time scale is much longer.

\begin{figure*}[t]
    \centering
    \includegraphics[width=\textwidth]{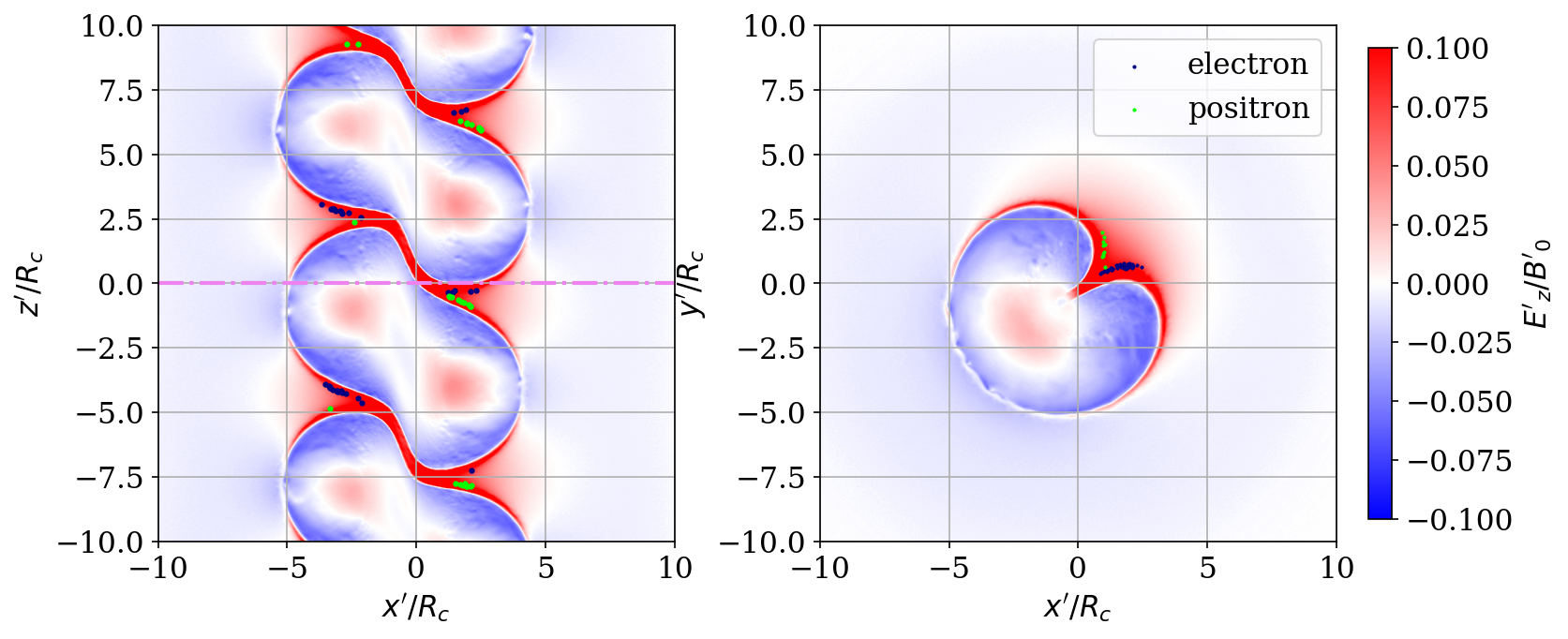}
    \caption{Location of the energetic particles $\gamma' > 10$ at $t' = 57 r_c/c$ in the case with the synchrotron cooling: a) $y'=0$ slice; b) $z'=0$ slice which is shown on (a) with a violet dash-dot line. The color bar is showing the $E'_z/B_0$ saturated at $\pm0.1$ in each view; the blue dots are electrons and green ones are positrons. The asymmetric distribution of electrons and positrons around the kinked jet is visible; this happens due to the double-layered current sheet structure.}
    \label{fig:CS}
\end{figure*}

To localize regions where particles are accelerated, we examine slices of the simulation box and study the particle distribution across different regions around the time $t'=57r_c/c$ when the most efficient particle acceleration happens (Figure~\ref{fig:CS}). 
We focus on the cooling run, because the short cooling time of the highest energy particles means that they do not travel far from their sites of acceleration. Around $t'=57r_c/c$, the kink instability is in the nonlinear evolutionary phase where the plasma column is developing an expanding helical core.
In a slice at $y'=0$, corresponding to a side view of the core in the $x'-z'$ plane, the helical structure appears as connected lobes. The accelerated particles are located in between the lobes, where $E_z'$ exhibits a clear positive maximum. This region turns out to be a thinning current sheet with a double-layered structure. Interestingly, accelerated electrons and positrons are located on different sides of the helical structure, as shown in Figure \ref{fig:CS}.

In this paper, we will focus on the radiation signatures of the accelerated particles. We leave the detailed study of the particle acceleration mechanisms to a future work.

\section{Radiation signatures} \label{sec:res}


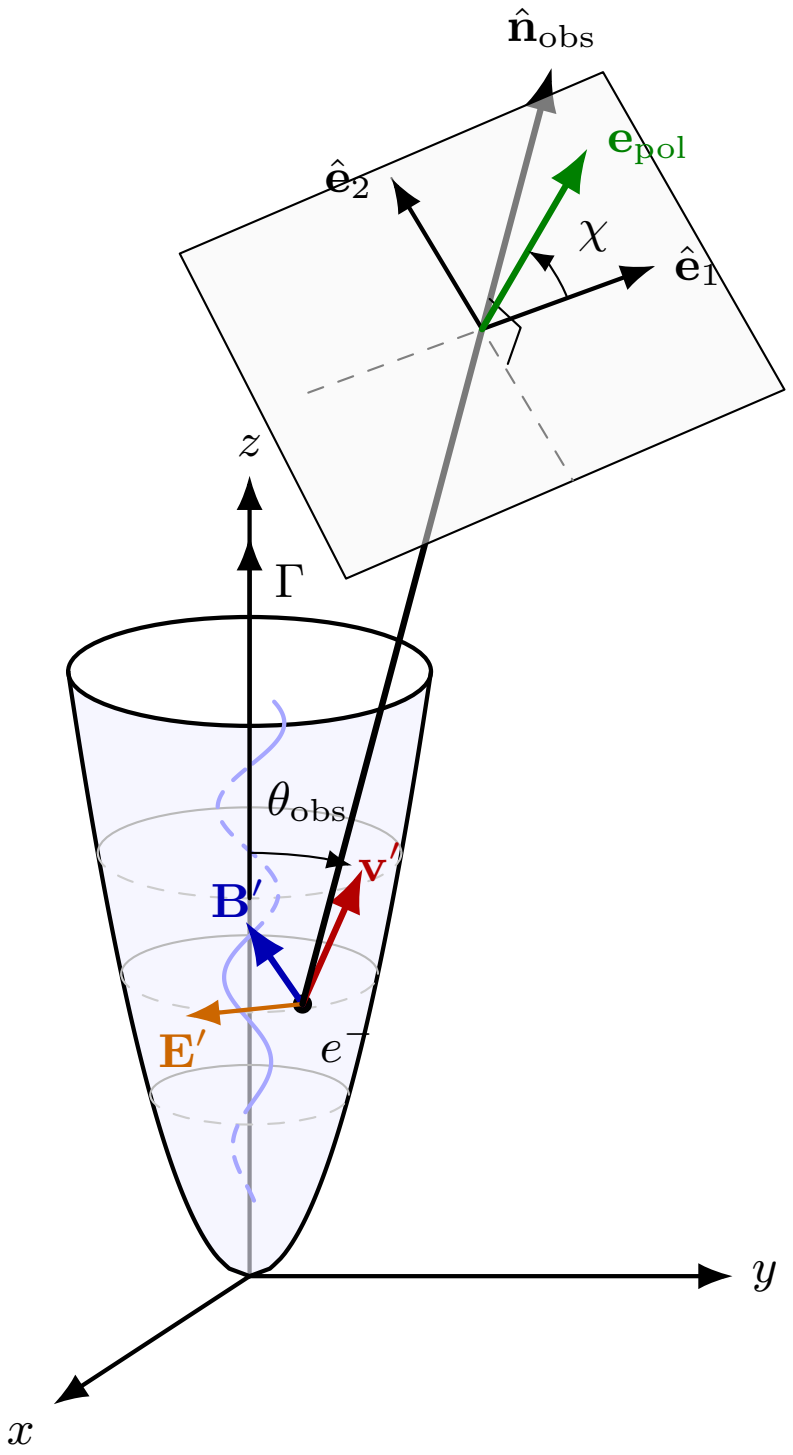
\begin{figure}[ht]
\centering
\begin{tikzpicture}[
>=Latex,
line cap=round,
line join=round,
every node/.style={font=\small},
axis/.style={->,thick},
vec/.style={->,very thick},
thinvec/.style={->,thick},
]

\coordinate (O) at (0,0);
\draw[axis] (O) -- (-1.3,-0.85) node[below left] {$x$};
\draw[axis] (O) -- (3.2,0) node[right] {$y$};
\coordinate (Ztop) at (0,5.3);
\draw[axis] (O) -- (Ztop) node[above] {$z$};


\fill[blue!6, opacity=0.6]
  (0,0) -- plot[domain=0.05:4.0, samples=60, smooth] ({-0.6*sqrt(\x)}, \x)
  arc[start angle=180, end angle=360, x radius=1.2, y radius=0.36]
  -- plot[domain=4.0:0.05, samples=60, smooth] ({0.6*sqrt(\x)}, \x)
  -- cycle;

\draw[thick] (0,0) -- plot[domain=0.05:4.0, samples=60, smooth] ({-0.6*sqrt(\x)}, \x);
\draw[thick] (0,0) -- plot[domain=0.05:4.0, samples=60, smooth] ({ 0.6*sqrt(\x)}, \x);

\draw[gray!40, thin, dashed] (-0.657, 1.2)
  arc[start angle=180, end angle=360, x radius=0.657, y radius=0.197];
\draw[gray!40, thin, dashed] (-0.849, 2.0)
  arc[start angle=180, end angle=360, x radius=0.849, y radius=0.255];
\draw[gray!40, thin, dashed] (-1.004, 2.8)
  arc[start angle=180, end angle=360, x radius=1.004, y radius=0.301];

\draw[gray!55, thin] (-0.657, 1.2)
  arc[start angle=180, end angle=0, x radius=0.657, y radius=0.197];
\draw[gray!55, thin] (-0.849, 2.0)
  arc[start angle=180, end angle=0, x radius=0.849, y radius=0.255];
\draw[gray!55, thin] (-1.004, 2.8)
  arc[start angle=180, end angle=0, x radius=1.004, y radius=0.301];

\draw[thick] (-1.2, 4.0)
  arc[start angle=180, end angle=-180, x radius=1.2, y radius=0.36];

\draw[blue!35, thick, dashed] plot[domain=0.5:1.13, samples=40, smooth]
  ({0.12*sqrt(\x)*sin(320*\x)}, \x);
\draw[blue!35, thick]        plot[domain=1.13:2.26, samples=40, smooth]
  ({0.12*sqrt(\x)*sin(320*\x)}, \x);
\draw[blue!35, thick, dashed] plot[domain=2.26:3.39, samples=40, smooth]
  ({0.12*sqrt(\x)*sin(320*\x)}, \x);
\draw[blue!35, thick]        plot[domain=3.39:3.8, samples=20, smooth]
  ({0.12*sqrt(\x)*sin(320*\x)}, \x);

\draw[thinvec] (0, 2.5) -- (0, 4.9);
\node[right] at (0.05, 4.6) {$\Gamma$};

\coordinate (P) at (0.35, 1.8);
\fill (P) circle (1.8pt);
\node[below right] at (P) {$e^-$};

\draw[vec, blue!70!black] (P) -- ++(-0.38, 0.55);
\node[left, blue!70!black] at (0.22, 2.5) {$\mathbf{B}'$};

\draw[vec, red!70!black] (P) -- ++(0.4, 0.9);
\node[above right, red!70!black] at (0.6, 2.5) {$\mathbf{v}'$};

\draw[thinvec, orange!80!black] (P) -- ++(-0.78, -0.08);
\node[below left, orange!80!black] at (-0.15, 1.75) {$\mathbf{E}'$};

\coordinate (Obs) at (2.0, 8.0);
\draw[->, very thick] (P) -- (Obs)
  node[above] {$\hat{\mathbf{n}}_{\rm obs}$};

\coordinate (Zref) at (0, 0.001);
\pic[draw, <-, angle radius=28mm, angle eccentricity=1.13,
     "$\theta_{\rm obs}$" font=\small]
  {angle = Obs--O--Zref};

\coordinate (Q) at ($(P)!0.72!(Obs)$);

\coordinate (PA) at ($(Q)+(-0.9,-1.65)$);
\coordinate (PB) at ($(Q)+(2.0,-0.4)$);
\coordinate (PC) at ($(Q)+(0.8,1.7)$);
\coordinate (PD) at ($(Q)+(-2.0,0.5)$);

\fill[gray!8, opacity=0.5] (PA) -- (PB) -- (PC) -- (PD) -- cycle;
\draw[thin] (PA) -- (PB) -- (PC) -- (PD) -- cycle;

\coordinate (R1) at ($(Q)+(0.05,0.2)$);
\coordinate (R2) at ($(Q)+(0.255,0.01)$);
\coordinate (R3) at ($(Q)+(0.17,-0.23)$);
\draw (R1) -- (R2) -- (R3);

\draw[dashed, gray] ($(Q)+(-1.15,-0.42)$) -- ($(Q)+(1.15,0.42)$);
\draw[dashed, gray] ($(Q)+(-0.6,1.0)$) -- ($(Q)+(0.6,-1.0)$);

\draw[thinvec] (Q) -- ++(+1.15,+0.42)
  node[right] {$\hat{\mathbf{e}}_1$};
\draw[thinvec] (Q) -- ++(-0.6,1.0)
  node[left] {$\hat{\mathbf{e}}_2$};

\draw[->, very thick, green!50!black] (Q) -- ++(0.7,1.2)
  node[right] {$\mathbf{e}_{\rm pol}$};

\coordinate (pol_vec) at ($(Q)+(0.7,1.2)$);
\coordinate (Chi) at ($(Q)+(1.15,0.42)$);
\pic[draw, ->, angle radius=6mm, angle eccentricity=1.6, "$\chi$"]
  {angle = Chi--Q--pol_vec};

\end{tikzpicture}

\caption{
Geometry of the problem. Our PIC simulation models a section of the jet in its comoving frame $S'$. The PIC simulation provides self-consistent information of the particle velocity $\mathbf{v}'$ and the electromagnetic fields $\mathbf{E}'$ and $\mathbf{B}'$ it experiences in $S'$. The corresponding quantities in the observer frame $S$ are obtained by a Lorentz transformation.
The emitted photon propagates toward the observer along $\hat{\mathbf n}_{\rm obs}$. In the observer frame $S$, the observed polarization direction is $\mathbf e_{\rm pol}$, with transverse basis vectors $\hat{\mathbf e}_1$ and $\hat{\mathbf e}_2$ defined perpendicular to the line of sight.
}
\label{fig:one_story_polarization}
\end{figure}

\subsection{Methodology}\label{subsec:rad_method}
As the main focus of this paper, we calculate the synchrotron radiation signatures of the kink unstable jet as seen by a distant observer at rest in the frame of the AGN. The method we use is similar to \cite{2021MNRAS.501.2836B} and \cite{cerutti2016}. Since our PIC simulations follow a section of the jet in its comoving frame, the whole simulation box would be moving with the jet bulk Lorentz factor $\Gamma$ with respect to the distant observer. Physical quantities in the observer frame $S$ are then connected to those in the jet comoving frame $S'$ through a Lorentz transformation (Appendix \ref{Appendix_A}). As an example, we assume that the jet moves along its axis (the $z$ axis) with a bulk Lorentz factor $\Gamma=10$. The observer views the jet at an angle $\theta_{\rm obs}$ with respect to the jet axis, and the azimuth angle of the observer as measured from the $x$ axis is $\phi_{\rm obs}$. The geometry is shown in Figure \ref{fig:one_story_polarization}. The observer direction is then given by the unit vector
\begin{equation}
\hat{\mathbf{n}} =
(\sin\theta_{\rm obs}\cos\phi_{\rm obs},
 \sin\theta_{\rm obs}\sin\phi_{\rm obs},
 \cos\theta_{\rm obs}).
\end{equation}

From the PIC simulations, we obtain self-consistent particle trajectories and electromagnetic field evolution. We then calculate the synchrotron radiation from the jet by post-processing the particle data from our PIC simulations. To construct the observed emission, we track about two percent of the particles, recording their positions, momenta, and the local electric and magnetic fields they experience in the jet comoving frame. These quantities are then boosted into the observer frame through a Lorentz transformation. For each individual particle, at any point along the trajectory, its synchrotron radiation depends on the component of the Lorentz force perpendicular to the particle velocity, expressed per unit rest mass
\begin{align}
    \bs{a}_{L\perp}\equiv \frac{\mathbf{F_{\perp}}}{m} = \frac{q}{m}\left(\bs{E} + \frac{\bs{v}}{c} \times \bs{B} 
    - (\bs{v}\cdot \bs{E}) \frac{\bs{v}}{v^2}\right),
\end{align}
where $q$ and $m$ are the charge and rest mass of the particle, respectively; $\mathbf{E}$ and $\mathbf{B}$ are the electric and magnetic fields at the location of the particle and $\mathbf{v}$ is its velocity, now in the observer frame. The emitted synchrotron radiation is polarized such that the electric field is parallel to the projected $\mathbf{a}_{L\perp}$ of the emitting particle on the plane of the sky\footnote{We focus on linear polarization in this work.}. To calculate the observed electric vector position angle (EVPA), we introduce two orthonormal basis vectors spanning the plane of the sky,
\begin{align}
\hat{\mathbf{e}}_1 = &
(-\sin\phi_{\rm obs},\cos\phi_{\rm obs},0), \\
\hat{\mathbf{e}}_2 = &
(-\cos\theta_{\rm obs}\cos\phi_{\rm obs},\nonumber\\
&-\cos\theta_{\rm obs}\sin\phi_{\rm obs},
 \sin\theta_{\rm obs}).
\end{align}
The polarization angle $\chi_i$ of the light emitted by the i-th particle, as measured from the $\hat{\mathbf{e}}_1$ axis, is then
\begin{equation}
    \chi_i=\tan^{-1}\left(\frac{\bs{a}_{L\perp,i}\cdot\hat{\mathbf{e}}_2}{\bs{a}_{L\perp,i}\cdot\hat{\mathbf{e}}_1}\right).
\end{equation}

To calculate the radiation spectrum, the polarization degree (PD) and polarization angle (PA), we compute the Stokes parameters $I$, $Q$, and $U$ in the observer frame by summing over the contribution from individual particles. The emission from a relativistically moving particle is beamed within a narrow cone of opening angle $\sim 1/\gamma$ around its direction of motion. In our calculations, we approximate the emission as purely along the particle velocity. For a particular line of sight, we assume that particles whose velocity is within a narrow angular range $\Delta\theta=0.1\,{\rm rad}=5.7^\circ$ with respect to the line of sight contribute to the observed emission. The observed stokes parameters are then obtained by summing over these particles
\begin{align}
    I(\nu)=&\sum_i w_i \frac{\sqrt{3}e^2}{c^2}a_{\perp i}F\left(x_i\right),\\
    Q(\nu)=&\sum_i w_i \frac{\sqrt{3}e^2}{c^2}a_{\perp i}G\left(x_i\right)\cos (2\chi_i),\\
    U(\nu)=&\sum_i w_i \frac{\sqrt{3}e^2}{c^2}a_{\perp i}G\left(x_i\right)\sin (2\chi_i),
\end{align}
where $w_i$ is the particle weight, $F(x)\equiv x\int_x^{\infty}K_{5/3}(\xi)d\xi$ and $G(x)\equiv xK_{2/3}(x)$ are the usual functions used in synchrotron radiation calculations~\citep{Rybicki}. For each particle, $x_i=\nu/\nu_c$, where $\nu_c$ is the critical synchrotron frequency
\begin{equation}
    \nu_c=\frac{3\gamma^2a_{\perp}}{4\pi c}.
\end{equation}
Note that these Stokes parameters have the unit of emitted \emph{power} per unit frequency.

To provide a scale for the synchrotron radiation frequency, we need to specify the physical value of the magnetic field. We have set $B_0/B_Q=4\times10^{-6}$, where $B_Q\equiv m_e^2c^3/(e\hbar)$ is the QED critical magnetic field. This value is chosen such that particles at the high energy end of the non-thermal spectrum would emit in the X-ray range. For example, a $\gamma'=10$ particle would emit a typical synchrotron photon at an energy of $\epsilon'=h\nu_c'=(3\gamma'^2/2)(B_0/B_Q)m_ec^2=0.3 \,\rm{keV}$ in the comoving frame, and an observed energy of $\epsilon_{\rm obs}\sim \Gamma \epsilon'=3\,\mathrm{keV}$.
The artificially high $B_0$ scale chosen here is to compensate for the limited scale separation of our simulations, but we expect the physics studied here to still hold in more realistic parameter regimes.

We calculate the stokes parameters as functions of time, for both the non-cooling run and the cooling run. As a first order approximation, we neglect the differences between the light travel times from different parts of the simulation box \citep[i.e., we use the fast light approximation, similar to][]{2021MNRAS.501.2836B}. We have checked that including the light travel time effect does not change the polarization signatures significantly. The Stokes parameters are calculated with an emission time interval $\Delta t'=1r_c/c$ of the comoving frame $S'$, corresponding to an observed time interval of $\Delta t=\Gamma\Delta t'(1-\beta_{\rm jet}\cos\theta_{\rm obs})$ in the observer frame $S$, where $\beta_{\rm jet}=\sqrt{1-1/\Gamma^2}$. Our results are presented below.

\begin{figure*}[t]
    \centering
    \includegraphics[width=\textwidth]{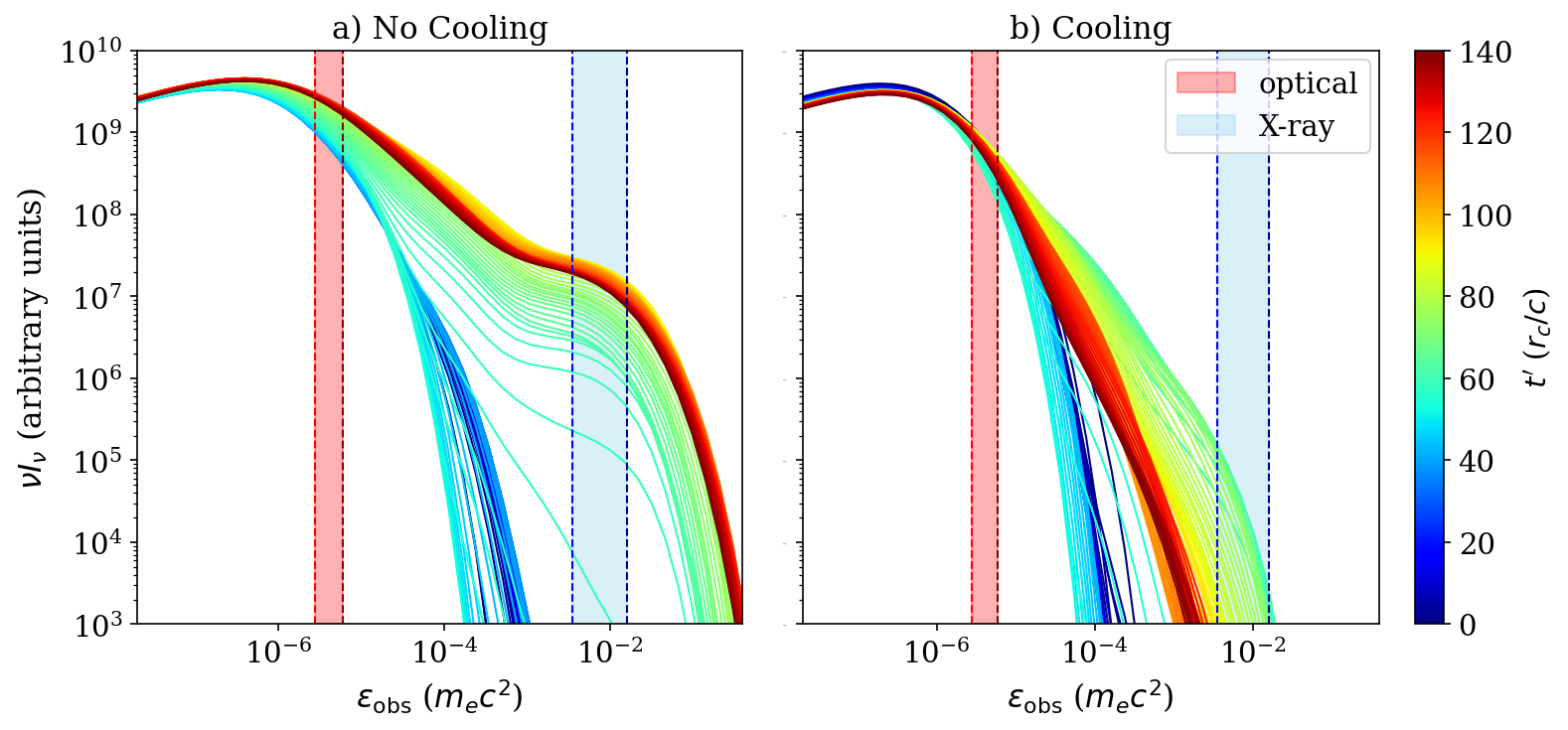}
    \caption{Radiation spectrum over time as seen by a fiducial observer in the direction given by $\cos\theta_{\rm obs}=\beta_{\rm jet}$ and $\phi_{\rm obs}=\pi/2$. For convenience, we show the emission at different comoving times $t'$, with colors going from dark blue to dark red as $t'$ increases. Panel a) shows the run without cooling, and panel b) shows the run with cooling. Shaded regions indicate the optical band (pink, 1.44~eV to 3.05~eV) and the X-ray band (blue, 1.82~keV to 8.18~keV) used in subsequent analyses.}
    \label{fig:Rad_spectra}
\end{figure*}

\subsection{Radiation spectrum}
We first focus on a particular observer located at $\cos\theta_{\rm obs}=\beta_{\rm jet}$ and $\phi_{\rm obs}=\pi/2$. The observed spectra throughout the evolution of the kink instability are shown in Figure~\ref{fig:Rad_spectra}. For convenience of comparison with Figure~\ref{fig:Energy_spectrum}, we show the radiation spectra at different comoving times $t'$.
The patterns present in the emission spectrum are compatible with the expected behavior of the particle energy distribution (Figure~\ref{fig:Energy_spectrum}). Since the highest energy particles are present in the cooling case at times $t'\sim60\,r_c/c$, the radiation intensity is also highest at that moment, and the nonthermal tail of the distribution is clearly present. In the plasma without cooling, the radiation also follows the particle energy distribution: it is highest at the latest time, and the high-energy nonthermal tail is prominent.

\subsection{Polarization characteristics}\label{subsec:pol}

\begin{figure*}
    \includegraphics[width=\textwidth]{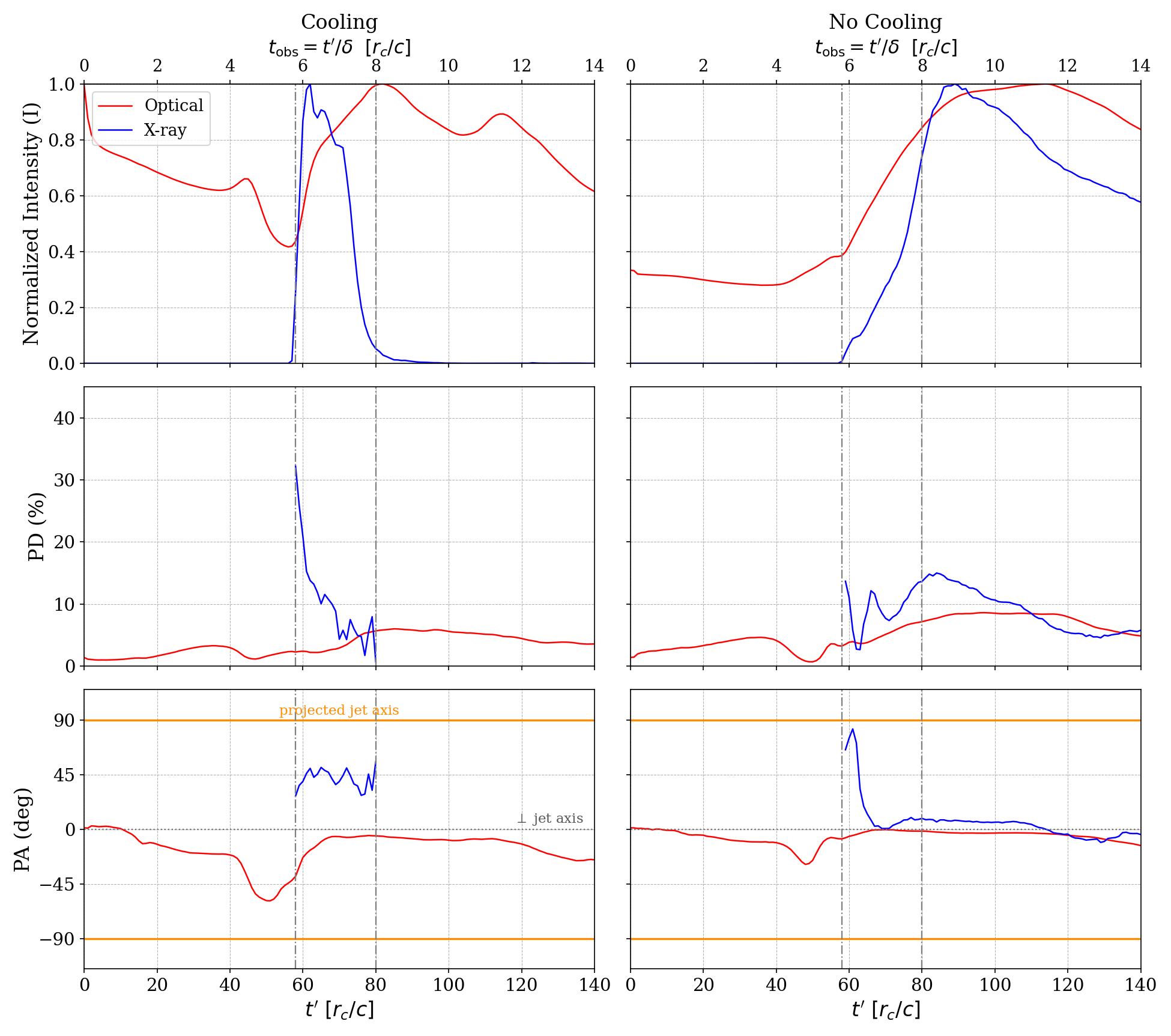}
    \caption{Radiation signatures for the fiducial observer ($\cos\theta_{\rm obs}=\beta_{\rm jet}$, $\phi_{\rm obs}=\pi/2$) in the optical (red) and X-ray (blue) bands. Left column: run with cooling. Right column: run without cooling. Top: intensity normalized to its maximum in each band. Middle: polarization degree. Bottom: polarization angle, where $0^\circ$ (dotted) is perpendicular to the projected jet axis and $\pm90^\circ$ (orange) is along it. The bottom axis gives the comoving time $t'$ and the top axis the observed time $t_{\rm obs}=t'/\delta$, both in units of $r_c/c$. Here $\delta=\Gamma=10$ where $\delta$ is the Doppler factor and $\Gamma$ is the Lorentz factor. Vertical dash-dotted lines mark the X-ray-bright phase of the cooling run, $t'\simeq58$--$80\,r_c/c$ ($t_{\rm obs}\simeq5.8$--$8\,r_c/c$). The X-ray PD and PA are shown only while the X-ray flux is non-zero. With cooling, the X-ray PD exceeds the optical PD by a factor of $\sim4$--$6$ near the X-ray peak, and the X-ray PA is offset from the optical PA by $\sim50^\circ$. Without cooling, the PD contrast is smaller and, once the X-rays are bright, the PA is the same in both bands.}
    \label{fig:Pol}
\end{figure*}

We compare the polarization signatures in two bands: optical, corresponding to 1.44~eV to 3.05~eV, and X-rays, roughly corresponding to the IXPE band, 1.82~keV to 8.18~keV (as indicated by the shaded bands in Figure \ref{fig:Rad_spectra}). We calculate the time series of the total intensity, polarization degree (PD), and polarization angle (PA) for each band. The results are shown in Figure \ref{fig:Pol}, with the cooling run on the left and the run
without cooling on the right.

In the cooling case, the X-ray intensity rapidly increases and reaches the peak around $t'=62 r_c/c$, shortly after the most efficient magnetic energy dissipation and particle acceleration during the nonlinear stage of the kink instability. Afterwards, the X-ray intensity declines due to the rapid cooling of the highest energy particles. The X-ray emission is only bright within $t'\simeq 58$ to $80r_c/c$. On the other hand, the optical intensity reaches the peak later, at $t'\sim 80 r_c/c$, and afterwards it only slightly decreases with time. 
During the X-ray bright period, the X-ray PD first reaches $> 20\%$, reduces to $10-15\%$ at the X-ray flare peak, then drops to $\sim 5\%$ as the X-ray flux declines, while the optical band starts with 2-3\% and rises to $\sim 6\%$ near the optical peak (towards the end of the X-ray flare). This results in an X-ray-to-optical PD ratio of up to roughly six before $t'=70r_c/c$, dropping to $\sim1$ towards the end of the X-ray flare.
The polarization angle during the X-ray bright phase remains relatively stable, staying within roughly $\pm10^\circ$ of ${\rm PA}\simeq40^\circ$ between $t'\simeq58$ and $80\,r_c/c$. Over the same interval the optical PA stays at $\simeq-5^\circ$ to $-10^\circ$, i.e., nearly perpendicular to the projected jet axis. Note that the projected jet axis has a position angle of $90^{\circ}$.
We think the reason behind the PD and PA features is that X-ray emitting particles remain localized due to their rapid cooling; they sample the relatively compact regions where they are accelerated, shown in Figure \ref{fig:CS}. Therefore, the X-ray PD is relatively high and the PA remains stable. In contrast, the optical emission arises from a broader spatial distribution of particles sampling more disordered magnetic regions, leading to strong cancellation in the Stokes parameters and PA variability.

In the case without cooling, both the X-ray and the optical intensities peak at later times well after $t'\sim 80r_c/c$, and only slightly decreases after the peak. The PD values are not lower than in the cooling run. The X-ray PD reaches $\simeq15\%$ at $t'\simeq84\,r_c/c$ and declines to $\simeq5\%$ by the end of the run. The optical PD rises to $\simeq7$--$9\%$ for $t'\simeq80$--$115\,r_c/c$, so the X-ray-to-optical PD ratio is at most $\sim2$ and drops to $\lesssim1$ at late times. Once the X-ray emission is bright ($t'\gtrsim68\,r_c/c$), the X-ray and optical PA agree to within $\sim10^\circ$, both close to $0^\circ$. The X-ray PA excursion to $\simeq80^\circ$ at $t'\simeq60\,r_c/c$ occurs while the X-ray flux is below $10\%$ of its maximum. This is consistent with the fact that without cooling, the accelerated particles eventually occupy most regions of the simulation box and sample the disordered magnetic field, leading to similar PD in both bands.

Radiative cooling therefore does not mainly raise the X-ray PD. Instead, it separates the X-ray and optical emission regions, which produces a larger PD contrast at the flare peak and an offset between the X-ray and optical PA.

\begin{figure}[h!]
    \centering
    \includegraphics[width=3.2 in]{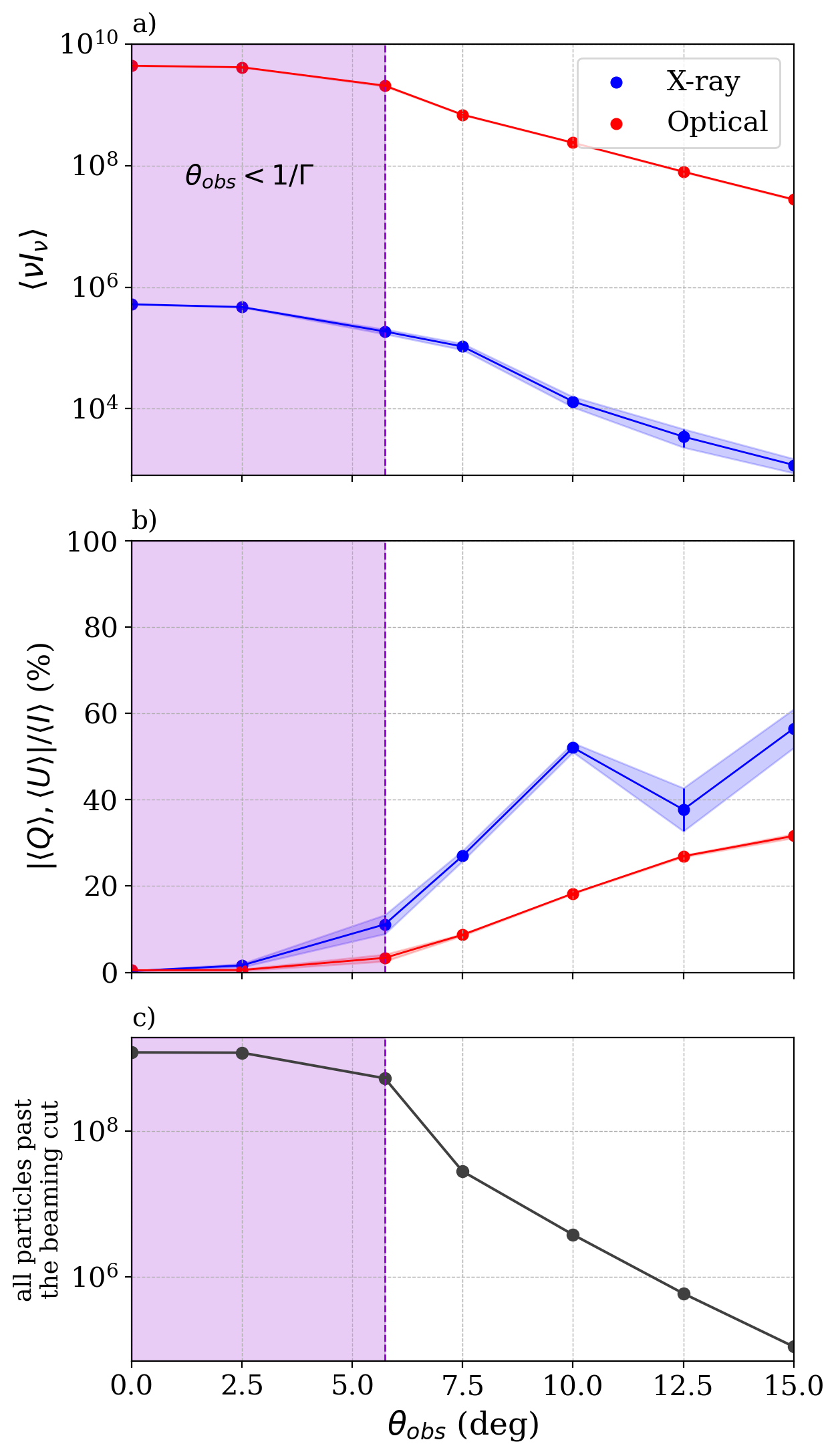}
    \caption{Dependence of the cooling-run emission on the polar viewing angle $\theta_{\rm obs}$. (a) Intensity $\langle\nu I_\nu\rangle$ and (b) time-averaged polarization degree $\langle{\rm PD}\rangle$ in the X-ray (blue) and optical (red) bands, averaged over the X-ray-bright phase $t'=58$--$80\,r_c/c$ and over four azimuthal angles
    $\phi_{\rm obs}=0^\circ$, $45^\circ$, $90^\circ$ and $135^\circ$. Shaded bands show the spread between the azimuthal angles. (c) Number of particles whose velocity lies within the angular cone $\Delta\theta=0.1$\,rad around the line of sight and that therefore contribute to the emission. The violet region marks $\theta_{\rm obs}<1/\Gamma$; the dashed line at $\theta_{\rm obs}=1/\Gamma\simeq5.7^\circ$ corresponds to the fiducial observer of Figures~\ref{fig:Rad_spectra} and \ref{fig:Pol}.}
    \label{fig:obs_a_x}
\end{figure}

To investigate the dependence of the polarization signatures on the observer line of sight, we consider $\theta_{\rm obs}=0^\circ$--$15^\circ$ and four azimuthal angles,
$\phi_{\rm obs}=0^\circ$, $45^\circ$, $90^\circ$ and $135^\circ$. We average the results over the X-ray-bright phase of the cooling run, $t'=58$--$80\,r_c/c$; the results are shown in Figure~\ref{fig:obs_a_x}. We find that the intensity remains approximately constant for different $\phi_{\rm obs}$, and decreases with increasing $\theta_{\rm obs}$, as expected from relativistic beaming. In addition, the polarization degree increases with increasing $\theta_{\rm obs}$ (Figure~\ref{fig:obs_a_x}b). 
This is consistent with the geometry: when viewed directly head-on, the contributions from all the toroidal components of the magnetic field get canceled out, leading to a PD consistent with 0; off-axis viewing angles break the symmetry and lead to non-zero PD that increases with the increased asymmetry. Another factor that contributes to this is the lower number of particles radiating along the line of sight at larger $\theta_{\rm obs}$ (Figure~\ref{fig:obs_a_x}c). The polarization angle shows a similar offset between optical and X-rays as in the left panel of Figure \ref{fig:Pol} for $\theta_{\rm obs}>2.5^{\circ}$, when the polarization degrees for both bands become significant.

\section{Discussion}
\subsection{Effect of cooling on kink-driven particle acceleration}\label{subsec:cooling}
Our simulations reproduce the two-stage energization that \citet{Davelaar2020} found for the decreasing-pitch equilibrium: fast acceleration by reconnection in the current sheets that form in the nonlinear stage, followed by slower heating in the turbulent phase. Strong synchrotron cooling affects only the second stage. It leaves the linear growth and the global dissipation unchanged, and the fast acceleration survives, but the turbulent energization cannot keep up with radiative losses, so the high-energy tail recedes after the dissipation peak and never develops the bump seen without cooling (Figure~\ref{fig:Energy_spectrum}). With cooling, the highest-energy particles therefore exist only during the fast dissipation phase, and because they cool before travelling far, they remain close to the current sheets where they are accelerated (Figure~\ref{fig:CS}). The X-ray emission thus comes from a much smaller volume than the optical emission. We argue that this spatial separation is the origin of the chromatic polarization features discussed below.

\subsection{Comparison with earlier polarization models}
\citet{2021MNRAS.501.2836B} used kink-driven reconnection in relativistic MHD simulations to make predictions for X-ray polarimetry of BL Lacs, injecting particles in current sheets with an efficiency proportional to the square of the current density and following them as they cool. They found that the PA evolves differently in the two bands, because each band probes different regions, but that the PD is similar, because even the optical-emitting particles stay near their injection sites. We also find a PA difference, in our case a nearly constant offset of $\sim50^\circ$ throughout the X-ray flare, but we find an X-ray PD excess by a factor of $\sim4$--$6$ near the flare peak. The difference likely arises from the origin of the optical-emitting particles. In \citet{2021MNRAS.501.2836B} they are injected at the same compact sites as the X-ray-emitting particles, whereas in our simulations a substantial part of the optical emission comes from particles distributed throughout the jet column (Section~\ref{subsec:limits}), which sample a wide range of field orientations. Without cooling, newly accelerated particles contribute more to the optical band, which would explain the higher optical PD in that run; there the PA is the same in both bands and the PD differs by at most a factor of $\sim2$, confirming that the chromatic features are set by cooling.

In the global MHD simulations of \citet{2017ApJ...835..125Z}, nonthermal particles injected in proportion to the local magnetic energy conversion rate produced large optical PA swings in strong flares, when emission from the region dominated by the axial field outshone the quiescent emission dominated by the toroidal field. In our cooling run, the optical emission near the X-ray peak is not dominated by newly energized particles, and the optical PA stays close to its pre-kink orientation.

Combined PIC and polarized radiation-transfer studies of local reconnection layers and turbulence by Zhang and collaborators are a closer analogue to our approach. \citet{2020ApJ...901..149Z} found that reconnection with a significant guide field, the regime relevant to kink-unstable jets \citep{Davelaar2020}, produces a PD much higher than typically observed in blazars, while large PA rotations ($\gtrsim90^\circ$) arise only from reconnection between nearly antiparallel fields. Our X-ray PD near the flare peak is only $\simeq10$--$15\%$, likely because the X-ray emission combines several current sheets with different orientations, and because for an observer close to the jet axis the contributions of the toroidal field partly cancel (Section~\ref{subsec:pol}). The absence of large PA rotations in our simulations is consistent with their finding. \citet{2021ApJ...912..129Z} found similar time-averaged intrinsic PDs in the optical and X-ray bands, with a more variable X-ray PA that can reduce the exposure-integrated X-ray PD below the optical value. In our model the X-ray PA is instead stable, and the X-ray PD exceeds the optical PD, as observed in Mrk~501 and PKS~2155$-$304 \citep{Liodakis2022, Kouch2024}. Finally, \citet{2023ApJ...949...71Z} showed that turbulence with fluctuations comparable to the mean field produces stochastic PA swings of arbitrary amplitude and direction. The turbulence excited by the kink instability is much weaker: \citet{Davelaar2020} found relative fluctuations of $\lesssim10\%$ in the decreasing-pitch configuration. 
Consistently, the PA varies by only $\sim10^\circ$ during the turbulent phase, even in the run without cooling, whose X-ray emission remains bright at that stage (Figure~\ref{fig:Pol}).

Other radiation-transfer models emphasize the geometry of the emitting region. In the shock-in-jet model of \citet{Haocheng2014}, a shock compressing a helical field produces PA rotations by $\gtrsim180^\circ$; our kink-driven model produces no such coherent rotations. Using a multi-zone synchrotron model, \citet{Ben2026} showed that the integrated X-ray PD and PA depend sensitively on how the different zones contribute to the total Stokes parameters and on how coherent their field orientations are. The kink instability provides a physical origin for such multi-zone structure, with cooling restricting the X-ray emission to the vicinity of a few current sheets.

\subsection{Comparison with IXPE observations}\label{subsec:ixpe}
In high-synchrotron-peaked (HSP) BL Lacs, IXPE finds X-ray PDs of typically $\sim10$--$30\%$, exceeding the optical PD by a factor of $\sim2$--$7$ \citep{Liodakis2022, Kouch2024}. For our fiducial observer at $\theta_{\rm obs}=1/\Gamma$, the X-ray PD in the cooling run first exceeds $20\%$ and is $\simeq10$--$15\%$ near the flare peak, and the X-ray-to-optical PD ratio is $\sim4$--$6$, both within the observed ranges. Without cooling, the ratio is at most $\sim2$. The PD depends on viewing angle and nearly vanishes on the jet axis, but the X-ray PD exceeds the optical PD at all viewing angles we considered (Figure~\ref{fig:obs_a_x}).

The higher X-ray than optical PD has been interpreted as evidence for energy-stratified shock acceleration: the X-ray-emitting electrons cool within the compressed, ordered field near the shock, while the optical-emitting electrons fill a larger, more turbulent volume downstream \citep{Liodakis2022, 2024A&A...685A.117M, Kouch2024, 2025ApJ...986..230M}. Our cooling run produces the same stratification without a shock (Section~\ref{subsec:cooling}). Energy stratification is thus a generic consequence of localized acceleration combined with fast synchrotron cooling, and a higher X-ray than optical PD alone cannot distinguish between shock acceleration and kink-driven reconnection.

The PA depends more directly on the magnetic geometry, and IXPE observations show a variety of PA behavior. In Mrk~501, the X-ray and optical PAs were both close to the projected radio jet axis \citep{Liodakis2022}. In PKS~2155$-$304, the X-ray PA stayed close to the parsec-scale jet direction while the optical PA varied by about $50^\circ$ \citep{Kouch2024}. In Mrk~421, the X-ray PA rotated by $\gtrsim360^\circ$ over $\sim5$\,days with no comparable rotation at longer wavelengths \citep{2023NatAs...7.1245D}, and changed by $\sim90^\circ$ in a later campaign \citep{2025ApJ...986..230M}. A transverse shock can produce a PA along the projected jet axis if the compressed field dominates the emission. In our cooling run, the optical PA is nearly perpendicular to the projected jet axis, while the X-ray PA, set by the field near the current sheets, is stable through the flare and offset from the optical PA by $\sim50^\circ$; this offset persists for $\theta_{\rm obs}>2.5^\circ$. These results describe a single decreasing-pitch equilibrium, and how the PA in each band depends on the pitch profile remains open.

\subsection{Limitations}\label{subsec:limits}
The main limitation of our simulations is the limited separation between macroscopic and kinetic scales: the jet core radius is only $r_c\approx20\,c/\omega_p'$ and $200\,c/\omega_B'$, many orders of magnitude smaller in kinetic units than in a blazar jet. As a result, the nonthermal tail spans little more than a decade in energy ($\gamma'_{\rm max}\simeq16$ with cooling and $\simeq50$ without), and the low-energy peaks of the particle and synchrotron spectra reflect the heated initial thermal plasma rather than the synchrotron peak of blazar SEDs. Only the nonthermal part of the spectrum can be compared with observations. This affects our optical band, which lies only about an order of magnitude in photon energy above the thermal peak, so particles from the initial thermal population contribute substantially to it (Figure~\ref{fig:Rad_spectra}). In the cooling run, the optical intensity during the X-ray flare is comparable to its initial value, and the optical PD ($\simeq2$--$3\%$) and PA stay close to their pre-kink values (Figure~\ref{fig:Pol}). A slowly cooling population that fills a larger volume than the current acceleration sites is plausible in real jets, but in our setup its distribution and the field it samples are set by the initial equilibrium, so the optical PD, and hence the X-ray-to-optical PD ratio and the PA offset between the bands, depend partly on this assumption. Without cooling, the optical intensity rises to about three times its initial value, and newly accelerated particles dominate the optical band at late times. The limited energy range also sets our cooling strength: X-ray-emitting electrons in HSPs have $\gamma\sim10^{5}$--$10^{6}$ \citep{2011ApJ...736..131A, 2011ApJ...727..129A}, whereas ours have $\gamma'\sim10$, so we rescale $r_e/r_c$ to make them cool on a dynamical timescale (Section~\ref{sec:num}).

Our setup is also idealized in other respects: a pair plasma; a single decreasing-pitch force-free equilibrium with one magnetization ($\sigma_0=111$); a static jet section in its comoving frame, without velocity shear, rotation or expansion; and a box periodic along $z'$ that contains three wavelengths of the fastest-growing mode, which excludes longer-wavelength modes. Finally, with cooling the X-ray emission is a single episode lasting $\simeq2.2\,r_c/c$ in observer time ($\approx4$--$40$\,days for $r_c\sim5\times10^{15}$--$5\times10^{16}$\,cm). This is longer than a typical IXPE exposure, but HSPs remain bright X-ray sources for much longer. Persistent emission would require repeated or continuous dissipation along the jet, and superposing episodes with different PAs would likely lower the PD averaged over long timescales.

\section{Conclusion} \label{sec:con}

We have performed three-dimensional PIC simulations of the kink instability in the local comoving frame of a force-free relativistic jet, with and without strong synchrotron cooling, and computed the synchrotron spectra, light curves and polarization seen by a distant observer. Our main results are as follows.
\begin{enumerate}
    \item Cooling does not affect the linear growth of the kink or the global dissipation: in both runs the growth rate is $\Lambda=0.19\,c/r_c$ and about $35\%$ of the magnetic energy is dissipated. The fast acceleration in current sheets during the nonlinear stage survives strong cooling, with the highest particle energies reached at the peak of the dissipation rate. The slower energization in the subsequent turbulent phase cannot compensate for radiative losses, so the nonthermal tail recedes once the fast dissipation phase ends.
    \item With cooling, the X-ray emission is a short flare that peaks just after the maximum of the dissipation rate and comes from particles that stay close to the current sheets where they are accelerated. The optical emission comes from a much larger volume and peaks $\sim20\,r_c/c$ later.
    \item With cooling, the X-ray PD near the flare peak is $\simeq10$--$15\%$ for an observer at $\theta_{\rm obs}=1/\Gamma$, about $4$--$6$ times the optical PD, within the range observed by IXPE in HSP blazars, and the X-ray PA is offset from the optical PA by $\sim50^\circ$. Without cooling, the PD ratio is at most $\sim2$ and the PA is the same in both bands. Cooling therefore sets the chromatic polarization by controlling how localized the X-ray-emitting particles are, although the optical PD also depends on the pre-existing optical-emitting particles.
    \item This energy stratification arises without a shock, so a higher X-ray than optical PD alone cannot distinguish shock acceleration from kink-driven reconnection. The PA orientation found here applies to the particular magnetic configuration we simulated. The range of PA behavior observed across HSP sources and epochs motivates exploring other field geometries (Section~\ref{subsec:ixpe}).
    \item The PD depends strongly on the viewing angle. It nearly vanishes for an observer on the jet axis, where the contributions of the toroidal field cancel, and increases with $\theta_{\rm obs}$ as this symmetry is broken, while the intensity drops. The X-ray PD exceeds the optical PD at all viewing angles we considered, the PA offset between the bands persists for $\theta_{\rm obs}>2.5^\circ$, and the dependence on the azimuthal viewing angle is weak.
\end{enumerate}
Whether other pitch profiles or viewing angles can produce a PA aligned with the jet axis, and how our results change with a larger separation between kinetic and macroscopic scales, are important questions for future work, together with a detailed analysis of the particle acceleration mechanisms.

\begin{acknowledgments}
We thank Paulo Alves, Manel Errando, Gabrielle Guttormsen, Henric Krawczynski, Lorenzo Sironi, and Haocheng Zhang for helpful discussion. 
We acknowledge the use of Claude
(Claude Opus 5.5, Anthropic) and ChatGPT (GPT-6.2 Astra, OpenAI) to optimize the analysis scripts and suggest language improvements to the manuscript. Responsibility for the final manuscript lies entirely with the authors.
This research is supported by NASA grant 80NSSC25K0080. AC and YY acknowledge support from NSF grants DMS-2235457 and
AST-2308111. AC acknowledges additional support from NASA grant
80NSSC24K1095. YY also acknowledges support from the Multimessenger Plasma
Physics Center (MPPC), NSF grant PHY-2206608, and support from the Simons
Foundation (MP-SCMPS-00001470). We thank the hospitality of the Kavli Institute for Theoretical Physics (KITP), where significant progress of this research was made. This research was supported in part by grant NSF PHY-2309135 to the KITP. This research used resources of the Oak
Ridge Leadership Computing Facility at the Oak Ridge National Laboratory,
which is supported by the Office of Science of the U.S. Department of Energy
under Contract No. DE-AC05-00OR22725. 
The authors also acknowledge the Research Infrastructure Services (RIS) group at Washington University in St. Louis for providing computational resources and services that were used to generate parts of the research results delivered within this paper.
\end{acknowledgments}

%

\software{Aperture\footnote{https://github.com/fizban007/Aperture4}}

\newpage
\appendix
\section{Lorentz transformations}\label{Appendix_A}
The observer in the frame $S$ is looking at the jet while the jet's comoving frame is $S'$, which moves with velocity $V=\beta c$ along the $+z$ axis with respect to $S$. We write
\begin{equation}
\Gamma = \frac{1}{\sqrt{1-\beta^2}}, \qquad \beta = \frac{V}{c}.
\end{equation}
Throughout we use Gaussian units, consistent with the main text.
 
We write the particle kinematics in terms of the four-velocity
\begin{equation}
U^\mu = \frac{dx^\mu}{d\tau} = \gamma\left(c,\,\mathbf{v}\right),
\qquad \gamma = \left(1-v^2/c^2\right)^{-1/2},
\qquad U^\mu U_\mu = c^2,
\end{equation}
where $\mathbf{v}$ is the particle velocity and $\gamma$ its Lorentz factor. Being a four-vector, $U^\mu$ transforms linearly under the boost:
\begin{align}
U^0 &= \Gamma\left(U'^0 + \beta\,U'^z\right), \\
U^x &= U'^x, \\
U^y &= U'^y, \\
U^z &= \Gamma\left(U'^z + \beta\,U'^0\right).
\end{align}
The transverse components are unchanged by the boost. The particle momentum is $\mathbf{p}=m_e\mathbf{U}$ and its Lorentz factor is $\gamma=U^0/c$, so the three-velocity in the observer frame follows as $\mathbf{v}=c\,\mathbf{U}/U^0$. Written out, this is the usual velocity-addition law,
\begin{align}
v_x &= \frac{v'_x}{\Gamma\left(1 + \beta v'_z/c\right)},\\
v_y &= \frac{v'_y}{\Gamma\left(1 + \beta v'_z/c\right)},\\
v_z &= \frac{v'_z + V}{1 + \beta v'_z/c}.
\end{align}
The electromagnetic fields transform with the components parallel to the boost unchanged and the transverse components mixing as
\begin{align}
\mathbf{E}_\parallel &= \mathbf{E}'_\parallel, &
\mathbf{B}_\parallel &= \mathbf{B}'_\parallel, \\
\mathbf{E}_\perp &= \Gamma\left(\mathbf{E}' - \bs{\beta}\times\mathbf{B}'\right)_\perp, &
\mathbf{B}_\perp &= \Gamma\left(\mathbf{B}' + \bs{\beta}\times\mathbf{E}'\right)_\perp,
\end{align}
where $\bs{\beta}=\beta\hat{\mathbf{z}}$. In components,
\begin{align}
E_x &= \Gamma \left(E'_x + \beta B'_y \right), &
B_x &= \Gamma \left(B'_x - \beta E'_y \right), \\
E_y &= \Gamma \left(E'_y - \beta B'_x \right), &
B_y &= \Gamma \left(B'_y + \beta E'_x \right), \\
E_z &= E'_z, & B_z &= B'_z .
\end{align}
Here, the primed quantities are the quantities in the comoving frame and the ones on the left side of the equations are the ones in the observer frame.

\bibliography{references}{}
\bibliographystyle{aasjournalv7}



\end{document}